\documentclass[11pt]{article}
\usepackage[a4paper,margin=27mm]{geometry}
\usepackage[T1]{fontenc}
\usepackage{lmodern}
\usepackage{amsmath,amssymb,amsthm}
\usepackage{booktabs,graphicx}
\usepackage[round,authoryear]{natbib}
\usepackage{microtype}
\usepackage[hidelinks]{hyperref}

\newtheorem{theorem}{Theorem}
\newtheorem{proposition}{Proposition}
\newtheorem{corollary}{Corollary}
\newtheorem{lemma}{Lemma}

\theoremstyle{remark}
\newtheorem{remark}{Remark}

\newcommand{\E}{\mathbb{E}}
\newcommand{\R}{\mathbb{R}}
\newcommand{\pr}{\operatorname{pr}}
\newcommand{\var}{\operatorname{var}}
\newcommand{\ind}{\mathbf{1}}
\newcommand{\supnorm}[1]{\lVert #1\rVert_\infty}
\title{Separating two baselines in generated distributions\\by varying the generator mass}
\author{Felipe Ricardo Santos de Gusmão\\[2pt]
{\small Instituto de Matemática, Estatística e Física (IMEF)}\\
{\small Universidade Federal do Rio Grande (FURG), Rio Grande, RS, Brazil}
\and
Ânttony Teixeira de Oliveira\\[2pt]
{\small Instituto de Matemática, Estatística e Física (IMEF)}\\
{\small Universidade Federal do Rio Grande (FURG), Rio Grande, RS, Brazil}
\and
Pâmella Bezerra Cavalcanti Teixeira\\[2pt]
{\small Centro de Ciências Computacionais (C3)}\\
{\small Universidade Federal do Rio Grande (FURG), Rio Grande, RS, Brazil}}
\date{}

\begin{document}
\maketitle

\begin{abstract}
An interval-generated distribution assigns to each threshold the probability that a known generator places between two moving endpoints, and each endpoint may be driven by its own baseline distribution. Even when each endpoint identifies its baseline, the two contributions can trade off, so one generated law need not identify the pair. We describe every decomposition compatible with a single observed law and give sharp pointwise bounds. Changing the generator mass on either side of the split point, while keeping the conditional generator laws fixed, turns the problem into a two-component mixture with known, varying concentrations. For independent observations with arbitrary known weights, let $D$ be the sum of squared deviations of the weights from their mean. At any fixed threshold, the pointwise minimax mean squared error for the difference of the two contributions, over pairs of continuous distribution functions, is of order $(1+D)^{-1}$ for every deterministic design; as $D$ tends to infinity, it is asymptotic to $1/(4D)$. This minimax risk is the same whether estimators use the full observations or only their indicators at the threshold. Uniformly consistent estimation is therefore possible if and only if $D$ diverges, and the sample size alone does not determine precision. We also give distribution-free finite-sample confidence bands whose width, of order $D^{-1/2}$, is rate-optimal for the contrast, optimal allocations, and a comparison with tail identification under Weibull restrictions. A third weight permits a distribution-free test of the affine interpolation restriction that shared contributions impose; this restriction is necessary but not sufficient for shared contributions.
\end{abstract}

\noindent\textit{Some key words:} Experimental design; Generated distribution; Identification; Minimax estimation; Mixture with varying concentrations; Van Trees inequality.

\smallskip
\noindent\textit{MSC 2020:} Primary 62G05; secondary 62C20, 62K05, 62E10.

\section{Introduction}\label{sec:intro}

Many recent families of continuous distributions are generated by integrating a known generator distribution between limits that depend on baseline distributions \citep{tx, brito}. In the interval construction of \citet{brito}, the upper limit may depend on one baseline and the lower limit on another, so a single generated distribution carries two baselines. \citet{wind} proposed such a model for wind speed, with a standard normal generator, the odds of a first baseline as the upper limit and the log survival function of a second baseline as the lower limit. Their Theorem~2.1 states that separate identifiability of the two baseline families implies identifiability of the generated family. \citet[Ch.~5]{book} give a counterexample to this implication and prove identifiability for the particular normal--Weibull--Weibull model fitted by \citet{wind}. The general implication therefore fails, although the fitted model is identified.

The source of the difficulty is that an observation does not reveal which endpoint produced it. Each endpoint contributes a part of the generated law, and the two parts can trade off against each other without changing their sum. This paper asks two questions. What exactly does one generated law identify? And what additional experimental variation restores identification, at what statistical cost?

Our answer to the second question is to change the generator mass on either side of its split point while keeping the two conditional generator laws fixed. The generated laws then form a two-component mixture with known, varying concentrations. Weighted empirical distribution functions for that model go back at least to \citet{mai94, mai96} and are developed by \citet{ms}; we use their linear inversion principle. \citet{mai96} already establishes efficiency of these estimators of the component distributions. Our focus is the passage from an interval generator to this experiment, the identified set for a single design, and the sharp loss of precision when the available generator masses approach one another.

The paper makes three contributions. First, Proposition~\ref{prop:fibre} describes all decompositions of a single generated law and gives the exact identified interval at each threshold; at a median of the observed law with equal mixing weights, the identified interval for either component value is $[0,1]$, and the two values sum to one. Second, Theorem~\ref{thm:risk} shows that, at any fixed threshold, the minimax mean squared error for the difference of the two contributions lies between $3/\{16(D+3\pi^2)\}$ and $1/(1+4D)$, where $D$ is the sum of squared centred weights, and that $D$ times this risk tends to $1/4$. Uniformly consistent estimation of both contributions is possible if and only if $D\to\infty$. Designs with two distinct weights identify the pair in the population, yet may keep $D$ bounded; for such designs the sample size alone gives the wrong scale of precision. The least-squares weights are known to be optimal among linear unbiased estimators \citep{ms}. Theorem~\ref{thm:risk} complements these efficiency results with non-asymptotic minimax bounds over all estimators, valid for every deterministic design, including designs in which $D/n\to0$ or $D$ stays bounded. As $D$ tends to infinity, the weighted estimator attains the first-order minimax risk among all estimators based on the full observations; for finite $D$ a shrunken contrast has strictly smaller maximal risk, so this optimality is asymptotic. The full observations add nothing to their indicators at the threshold: the two minimax risks coincide exactly for every design (Remark~\ref{rem:indicators}). In related work, \citet{ap} derived minimax separation rates for homogeneity testing over Besov classes under ill-conditioned mixing designs, governed by the smallest eigenvalue of a Gram matrix of the weights; for two components that eigenvalue lies between $D/n$ and $2D/n$ (Remark~\ref{rem:gram}). Here the target is a pointwise contrast of component distribution functions, and the risk has an exact first-order constant. Third, we give distribution-free finite-sample confidence bands whose width is rate-optimal for the contrast, optimal allocations, a distribution-free test of the affine interpolation restriction that shared contributions impose across three designs, and a comparison with identification from separated tails under Weibull restrictions.

The design route requires an actual protocol. For example, a protocol might draw the latent branch of the generator with a recorded probability and release only the resulting measurement and that probability. Assigning different weights in software to observations from a single natural population does not implement this protocol.

\section{Generated distributions and a single observed law}\label{sec:single}

\subsection{Normalized contributions}

Let $H$ be a known continuous, strictly increasing distribution function on $\R$, let $c\in\R$ be the split point, and put $w=1-H(c)$, the generator mass to the right of $c$. As $x$ increases, the upper endpoint $u(x)$ increases continuously from $c$ to $+\infty$ and the lower endpoint $l(x)$ decreases continuously from $c$ to $-\infty$; weak monotonicity suffices, and endpoint limits are used throughout. The generated distribution function is $F(x)=H\{u(x)\}-H\{l(x)\}$. When $u$ and $l$ are strictly monotone, $F$ is the law of $X=u^{-1}(T)$ if $T>c$ and $X=l^{-1}(T)$ if $T\le c$, where $T$ has distribution function $H$. The side of $c$ on which $T$ falls is the latent branch. We call $u$ and $l$ the endpoint functions and the distributions that drive them the baseline distribution functions. Define the normalized contributions, which are the component distribution functions of the mixture below,
\[
 U(x)=\frac{H\{u(x)\}-H(c)}{w},\qquad
 L(x)=\frac{H(c)-H\{l(x)\}}{1-w}.
\]
Both are continuous distribution functions: $U$ is the law of $X$ given $T>c$, and $L$ its law given $T\le c$. Conversely, any continuous distribution functions $U$ and $L$ arise from the endpoints $u=H^{-1}\{H(c)+wU\}$ and $l=H^{-1}\{H(c)-(1-w)L\}$, with values in the extended real line, and
\begin{equation}
 F=wU+(1-w)L.\label{eq:mix}
\end{equation}
With known one-to-one links between baselines and endpoints, the endpoints determine the baselines. Statements in the supremum norm below concern $U$ and $L$; translating a small error in $U$ or $L$ into an error in an unbounded endpoint requires a separate continuity bound for $H^{-1}$.

\subsection{Changing the generator mass}

Fix the two conditional generator laws, given $T>c$ and given $T\le c$, and change only the mass $w$. For $w'\in(0,1)$, let
\[
 H_{w'}(z)=\begin{cases}(1-w')H(z)/H(c), & z\le c,\\ 1-w'+w'\{H(z)-H(c)\}/w, & z>c.\end{cases}
\]
The two expressions agree at $c$, and $H_{w'}$ is the continuous, strictly increasing mixture that selects the right branch with probability $w'$ and then draws from the original conditional generator law on that branch. With the original endpoints, direct substitution gives $H_{w'}\{u(x)\}-H_{w'}\{l(x)\}=w'U(x)+(1-w')L(x)$. This construction specifies exactly what must be held fixed for a change of generator to amount to a change of one weight. The pure designs $w'\in\{0,1\}$, which draw from a single branch, are obtained as limits of this construction; $H_{w'}$ is then constant on one side of $c$, and generalized inverses replace inverses in the probabilistic representation of $X$.

\subsection{The identified set of one design}

\begin{proposition}[Single-design fibre]\label{prop:fibre}
Let $F$ be continuous and $0<w<1$. The pairs of distribution functions $(U,L)$ solving \eqref{eq:mix} correspond, up to $F$-null sets, to measurable functions $\rho$ with $0\le\rho\le1$ and $\int\rho\,dF=w$, through
\[
 dU=(\rho/w)\,dF,\qquad dL=\{(1-\rho)/(1-w)\}\,dF .
\]
All such $U$ and $L$ are continuous. At a threshold $x$ with $F(x)=p$, the identified set for $U(x)$ is exactly
\[
 \left[\max\{0,(p+w-1)/w\},\ \min\{1,p/w\}\right].
\]
\end{proposition}

\begin{proof}
If $(U,L)$ solves \eqref{eq:mix}, the measure $w\,dU$ is bounded above by $dF$, so its Radon--Nikodym derivative $\rho$ with respect to $dF$ lies in $[0,1]$ and integrates to $w$. Conversely, the two displayed measures are positive, have total mass one, combine with weights $w$ and $1-w$ to give $dF$, and have no atoms because $F$ has none. Because $0\le\rho\le1$, the mass $s=\int_{(-\infty,x]}\rho\,dF$ satisfies $\max(0,w-1+p)\le s\le\min(p,w)$. Every such value is attained: for $0<p<1$, take $\rho=s/p$ on $(-\infty,x]$ and $\rho=(w-s)/(1-p)$ elsewhere, which lies in $[0,1]$ exactly under these constraints. The cases $p\in\{0,1\}$ are immediate. Dividing by $w$ gives the interval.
\end{proof}

The interval is sharp at each threshold separately; a whole candidate curve must in addition obey the common domination in Proposition~\ref{prop:fibre}. At a median of $F$ with equal masses, $p=w=1/2$, the identified interval for either component value is $[0,1]$: an infinite sample from this single law says nothing about $U$ at that threshold taken alone. The pair is still constrained, since \eqref{eq:mix} gives $U(x)+L(x)=1$ there.

For parametric families $U_\beta$ and $L_\gamma$ indexed by a product parameter set, the map $(\beta,\gamma)\mapsto wU_\beta+(1-w)L_\gamma$ is injective if and only if $\beta\mapsto U_\beta$ and $\gamma\mapsto L_\gamma$ are injective and
\[
 w\{U_\beta-U_{\beta'}\}\ \cap\ (1-w)\{L_{\gamma'}-L_\gamma\}=\{0\},
\]
where braces denote sets of functions over all admissible indices. This is the difference-set criterion of \citet[Ch.~5]{book}: subtract two representations of $F$, and use the product structure of the parameter set for the converse. As a concrete collision, take $c=0$, $H=\Phi$, $w=1/2$, $U=W_s$ and $L=W_t$, where $W_s(x)=1-e^{-sx}$ for $x>0$ and $W_s(x)=0$ for $x\le0$, with $s>0$. The endpoints $u_s=\Phi^{-1}\{(1+W_s)/2\}$ and $l_t=\Phi^{-1}\{(1-W_t)/2\}$ are valid, each rate is identified by its own endpoint, and interchanging $s\ne t$ leaves $F=(W_s+W_t)/2$ unchanged. The labels are meaningful in the construction even though their assignment is invisible in the observation.

The same collision can be written in the coordinates of \citet{wind}, where the upper endpoint is the odds $G_1/(1-G_1)$ of a first baseline and the lower endpoint is the log survival function $\log(1-G_2)$ of a second. Define the baseline families
\[
 G_{1,s}=\frac{u_s}{1+u_s},\qquad G_{2,t}=1-e^{l_t},\qquad s,t>0.
\]
Both are families of distribution functions, each is injective in its rate, and their odds and log survival functions are $u_s$ and $l_t$. The generated law $(W_s+W_t)/2$ is invariant under interchanging $s\ne t$, so the two baseline families are separately identifiable while the generated family is not. Proposition~\ref{prop:tails} below gives a sufficient condition under which the particular normal--Weibull--Weibull model is nevertheless identified.

\section{Varying the generator mass}\label{sec:design}

\subsection{Model and estimators}

Observe independent $X_1,\dots,X_n$ with distribution functions
\begin{equation}
 F_i=L+w_i\Delta,\qquad \Delta=U-L,\label{eq:model}
\end{equation}
where each weight $w_i\in[0,1]$ is known and deterministic. The weights may form a triangular array changing with $n$, and repeated observations at a given weight are not required. Write $\bar w=n^{-1}\sum_i w_i$, $z_i=w_i-\bar w$, $D=\sum_i z_i^2$, $Y_i(x)=\ind\{X_i\le x\}$ and $\overline Y(x)=n^{-1}\sum_iY_i(x)$. Since $w_i\in[0,1]$, $D\le n/4$ and $|z_i|\le1$. When $D>0$, set
\begin{equation}
 \widehat\Delta(x)=D^{-1}\sum_{i=1}^n z_iY_i(x),\quad
 \widehat L(x)=\overline Y(x)-\bar w\,\widehat\Delta(x),\quad
 \widehat U(x)=\overline Y(x)+(1-\bar w)\widehat\Delta(x).
 \label{eq:estimate}
\end{equation}
Because $\sum_i z_i=0$ and $\sum_i z_iw_i=D$, all three estimators are unbiased. They use only the observations and the weights, not $H$ or $c$. In the population, two distinct weights determine $\Delta=(F_i-F_j)/(w_i-w_j)$ and hence the ordered pair $(U,L)$, however small the difference $w_i-w_j$.

\subsection{Minimax precision}

Let $\mathcal C$ be the set of pairs $(U,L)$ of continuous distribution functions on $\R$, and fix $x_0\in\R$. Define the minimax risk
\[
 R_n=\inf_{T}\ \sup_{(U,L)\in\mathcal C}\E\{T-\Delta(x_0)\}^2,
\]
where the infimum is over all measurable functions $T$ of $(X_1,\dots,X_n)$.

\begin{theorem}[Pointwise minimax risk for the component contrast]\label{thm:risk}
For every design with weights in $[0,1]$,
\[
 \frac{3}{16(D+3\pi^2)}\le R_n\le\frac{1}{1+4D};
\]
in particular $\{16\pi^2(1+D)\}^{-1}\le R_n\le (1+D)^{-1}$. Moreover:
\begin{enumerate}
\item[(i)] if $D\to\infty$, then $DR_n\to1/4$;
\item[(ii)] the minimax risk $\inf_T\sup_{\mathcal C}\E\supnorm{T-\Delta}^2$ lies between $R_n$ and $\min(1,16/D)$;
\item[(iii)] there exist estimators $(\widetilde U_n,\widetilde L_n)$ with $\sup_{\mathcal C}\E\big(\supnorm{\widetilde U_n-U}+\supnorm{\widetilde L_n-L}\big)\to0$ if and only if $D\to\infty$.
\end{enumerate}
\end{theorem}

The proof, in the Appendix, combines the risk of the shrunken contrast $\{4D/(1+4D)\}\widehat\Delta$ with the van Trees inequality applied to a least favourable submodel in which the observation, given its side of $x_0$, has a law free of the parameter. In that submodel the entire Fisher information lies in the indicator $\ind\{X_i\le x_0\}$, so the lower bound applies to estimators that use the full observations, including their distances from the threshold. When $D\to\infty$, the estimators in (iii) can be taken as monotone envelopes of the estimators in \eqref{eq:estimate}, with $\E\supnorm{\widehat U-U}^2\le20/D$ and $\E\supnorm{\widehat L-L}^2\le20/D$.

\begin{remark}
Among linear unbiased estimators $\sum_ia_iY_i(x_0)$ of $\Delta(x_0)$, the constraints are $\sum_ia_i=0$ and $\sum_ia_iz_i=1$, so the Cauchy--Schwarz inequality gives $\sum_ia_i^2\ge1/D$, with equality only for $a_i=z_i/D$. In this two-component model these least-squares weights coincide with the minimax weights of \citet{ms}. Theorem~\ref{thm:risk} adds that, to first order as $D\to\infty$, no estimator does better. For finite $D$, however, the unbiased contrast is not minimax. Its maximal risk is exactly $1/(4D)$, attained when $U(x_0)=L(x_0)=1/2$, whereas the shrunken contrast $\{4D/(1+4D)\}\widehat\Delta(x_0)$ has maximal risk at most $1/(1+4D)$; at $D=1$ the two bounds are $0.25$ and $0.20$. For small $D$ the constant estimator $0$ can also be far better than the unbiased one when $|\Delta|$ is small, and its maximal risk, one, is smaller than $1/(4D)$ when $D<1/4$. The ratio of the two bounds, $1+1/(4D)$, tends to one, and the exact minimax risk for finite $D$ remains open.
\end{remark}

\begin{remark}\label{rem:indicators}
The lower bound concerns estimators based on the full observations, but nothing is lost by reducing the data to $Y_1(x_0),\dots,Y_n(x_0)$: for every design, $R_n$ equals the minimax risk of the experiment that observes only these indicators. With $Q_\pm$ as in the proof of Theorem~\ref{thm:risk}, the pairs $U=uQ_-+(1-u)Q_+$ and $L=lQ_-+(1-l)Q_+$, for $u,l\in[0,1]$, realise every value of $\{U(x_0),L(x_0)\}$. In this submodel the indicators are sufficient, because given its side of $x_0$ each observation has law $Q_-$ or $Q_+$, so under squared loss conditioning an estimator on them does not increase its risk. Conversely, the risk of an estimator based on the indicators depends on $(U,L)$ only through $\{U(x_0),L(x_0)\}$, so its maximal risk over $\mathcal C$ equals its maximal risk over the submodel. Hence the minimax risks over all estimators and over indicator-based estimators coincide.
\end{remark}

\begin{remark}
The theorem separates identification from estimation. In a two-weight design, $D$ remains bounded if either group size remains bounded or the weight gap is $O(n^{-1/2})$; then no estimator is uniformly consistent, whatever the total sample size. With three or more weights, a rarely used weight does not by itself keep $D$ bounded.
\end{remark}

\begin{remark}\label{rem:gram}
Ill-conditioning of a mixing design is often measured by the smallest eigenvalue $\lambda_{\min}$ of the Gram matrix $G=n^{-1}\sum_iv_i^\top v_i$ with rows $v_i=(w_i,1-w_i)$ \citep{ap}. Here $\det G=D/n$, and the largest eigenvalue lies in $[1/2,1]$, because $(1,1)G(1,1)^\top/2=1/2$ and the trace of $G$ is at most one. Hence $D\le n\lambda_{\min}\le2D$, so $n\lambda_{\min}$ and $D$ are equivalent scales of design information.
\end{remark}

\subsection{Finite-sample confidence bands}

\begin{proposition}[Distribution-free bands]\label{prop:band}
Let $a=(a_1,\dots,a_n)$ be deterministic, let $X_1,\dots,X_n$ be independent with arbitrary distribution functions $F_1,\dots,F_n$, and put $r_\alpha=4+\{\log(1/\alpha)/2\}^{1/2}$ for $0<\alpha<1$. Then
\[
 \pr\Big\{\Big\lVert\sum_ia_i(Y_i-F_i)\Big\rVert_\infty>r_\alpha\lVert a\rVert_2\Big\}\le\alpha .
\]
Under \eqref{eq:model}, the bands $\widehat\Delta\pm r_\alpha D^{-1/2}$, $\widehat U\pm r_\alpha\{n^{-1}+(1-\bar w)^2/D\}^{1/2}$ and $\widehat L\pm r_\alpha\{n^{-1}+\bar w^2/D\}^{1/2}$ each cover the whole target function with probability at least $1-\alpha$, for every $n$, every design with $D>0$ and every pair $(U,L)$.
\end{proposition}

The three coefficient vectors are $z_i/D$, $n^{-1}+(1-\bar w)z_i/D$ and $n^{-1}-\bar wz_i/D$, whose squared norms are as displayed because $\sum_iz_i=0$. For $\alpha=0.05$, $r_\alpha=5.22$. The three coverage statements are individual, each uniform in $x$. The bands may be intersected with $[-1,1]$ or $[0,1]$ without loss of coverage, and joint coverage of $U$ and $L$ of at least $1-\alpha$ follows from the Bonferroni inequality when each band is computed at level $\alpha/2$. The constant $r_\alpha$ is conservative; see \S\ref{sec:numerical}.

Theorem~\ref{thm:risk} bounds the risk of point estimators; it does not by itself bound the width of a confidence set at a fixed level, because such a set may fail with probability $\alpha$. The following statement gives the width bound directly for the contrast.

\begin{proposition}[Optimal width for the contrast]\label{prop:width}
Let $0<\alpha<1/2$, let $0<c<(1-2\alpha)/\surd2$, and suppose that $D\ge16c^2$. Let $I$ be any interval, measurable in $(X_1,\dots,X_n)$, such that $\pr\{\Delta(x_0)\in I\}\ge1-\alpha$ for every $(U,L)\in\mathcal C$. Then there is $(U,L)\in\mathcal C$ with
\[
 \pr\big(|I|\ge cD^{-1/2}\big)\ge1-2\alpha-\surd2\,c>0 .
\]
\end{proposition}

Hence no honest confidence band for $\Delta$ has width of smaller order than $D^{-1/2}$ uniformly over $\mathcal C$, and the band of Proposition~\ref{prop:band} is rate-optimal. For the components, the radii depend on $n$ and $\bar w$ as well as on $D$, and a well-represented component can be estimated more precisely than the contrast.

\subsection{Allocation}

\begin{corollary}[Placement of the weights]\label{cor:design}
If the admissible masses lie in $[\omega_0,\omega_1]\subset[0,1]$, then $D\le n(\omega_1-\omega_0)^2/4$. For even $n$, equality holds when half of the observations are assigned to each extreme mass. With two masses separated by $g$ and used $m$ and $n-m$ times, $D=g^2m(n-m)/n$.
\end{corollary}

\begin{proof}
Averaging $(w_i-\omega_0)(\omega_1-w_i)\ge0$ over $i$ gives $D/n\le(\bar w-\omega_0)(\omega_1-\bar w)\le(\omega_1-\omega_0)^2/4$. The two-mass formula follows by evaluating the centred sum of squares.
\end{proof}

For odd $n$, $D$ is a convex function of each weight with the others fixed, so some maximizing design places every weight at an extreme mass; the two-mass formula then gives group sizes $(n-1)/2$ and $(n+1)/2$ and $D=(\omega_1-\omega_0)^2(n^2-1)/(4n)$.

Under balanced allocation, $D=ng^2/4$ and the worst-case pointwise standard deviation of $\widehat\Delta$ is exactly $1/(g\sqrt n)$. Total enrolment therefore cannot compensate for a gap of order $n^{-1/2}$. Placing a fraction $q$ of the observations at the midpoint $(\omega_0+\omega_1)/2$ and dividing the rest equally between $\omega_0$ and $\omega_1$ gives $D=(1-q)n(\omega_1-\omega_0)^2/4$, a relative efficiency of $1-q$. With equal group sizes, $q=1/3$, adding the midpoint reduces $D$ to two thirds of its two-point optimum; this is the price of the specification test in \S\ref{sec:check}. These allocations concern the unrestricted contrast with equal costs per observation; a design aimed at a particular quantile or with unequal costs has a different objective.

\section{One generator under a Weibull restriction}\label{sec:weibull}

The necessity part of Theorem~\ref{thm:risk} is uniform over unrestricted contributions. To see the role of this qualification, consider Weibull baselines with cumulative hazards $\theta_1x^{p_1}$ and $\theta_2x^{p_2}$ for $x>0$, all coefficients positive. As in \citet{wind}, take $c=0$, the baseline odds $u(x)=e^{\theta_1x^{p_1}}-1$ as upper endpoint and the log baseline survival function $l(x)=-\theta_2x^{p_2}$ as lower endpoint. For $t\ge0$, write $H^+(t)=1-H(t)$ and $H^-(t)=H(-t)$ for the right and left generator tails. The generated survival function on $x>0$ is
\[
 S(x)=H^+\big(e^{\theta_1x^{p_1}}-1\big)+H^-\big(\theta_2x^{p_2}\big).
\]
The following sufficient condition extends the normal calculation of \citet[Ch.~5]{book} to asymmetric generators.

\begin{proposition}[Recovery from separated tails]\label{prop:tails}
Suppose that $H$ is known, continuous and strictly increasing, that $-\log H^-(t)\sim\kappa t^r$ as $t\to\infty$ for some $\kappa,r>0$, and that $-\log H^+(t)/(\log t)^k\to\infty$ for every $k>0$. Then a single generated law identifies the ordered quadruple $(\theta_1,p_1,\theta_2,p_2)$.
\end{proposition}

\begin{proof}
Fix $k>p_2r/p_1$. Since $\log(e^{\theta_1x^{p_1}}-1)\sim\theta_1x^{p_1}$, the quantity $-\log H^+(e^{\theta_1x^{p_1}}-1)$ grows faster than any multiple of $x^{p_2r}$, whereas $-\log H^-(\theta_2x^{p_2})\sim\kappa\theta_2^rx^{p_2r}$. Hence the ratio of the first term of $S(x)$ to the second tends to zero, and $-\log S(x)\sim\kappa\theta_2^rx^{p_2r}$. The limit of $\log\{-\log S(x)\}/\log x$ is $p_2r$, and $x^{-p_2r}\{-\log S(x)\}\to\kappa\theta_2^r$; since $\kappa$ and $r$ are known, $p_2$ and $\theta_2$ are recovered. The residual $S(x)-H^-(\theta_2x^{p_2})$ equals $H^+(e^{\theta_1x^{p_1}}-1)$ and is positive. As $H^+$ is continuous and strictly decreasing, $\log\{1+(H^+)^{-1}(S(x)-H^-(\theta_2x^{p_2}))\}=\theta_1x^{p_1}$ for every $x>0$, and its values at $x=1$ and $x=2$ give $\theta_1$ and $p_1$.
\end{proof}

For the standard normal generator, $\kappa=1/2$ and $r=2$ by the Mills ratio; for the standard logistic generator, $\kappa=r=1$. The proof also allows different tail orders on the two sides, for example $H(-t)=e^{-t}/2$ and $1-H(t)=e^{-t^2}/2$ for $t\ge0$. Endpoint labels are recovered even when $\theta_1=\theta_2$ and $p_1=p_2$. The residual can, however, be extremely small at observable thresholds. Recovering the upper contribution requires subtracting two nearly equal quantities, which can make tail-based reconstruction numerically unstable. The proposition gives population identification only; a finite-sample error guarantee for fitting the Weibull parameters from one design would require control of a different inverse problem, whose degree of instability we do not quantify here.

\section{Checking the design assumption}\label{sec:check}

The design route rests on the assumption that the contributions $U$ and $L$ are common to all designs. Suppose that independent samples of sizes $m_1,m_2,m_3$ are available at three known weights $w_1<w_2<w_3$, with empirical distribution functions $\mathbb F_1,\mathbb F_2,\mathbb F_3$, and put $\lambda=(w_3-w_2)/(w_3-w_1)$. Common contributions imply the affine interpolation restriction $F_2=\lambda F_1+(1-\lambda)F_3$, which can be tested without distributional assumptions.

\begin{proposition}[Test of the interpolation restriction]\label{prop:check}
Let $\varepsilon_j=\{\log(6/\alpha)/(2m_j)\}^{1/2}$ and reject the hypothesis $F_2=\lambda F_1+(1-\lambda)F_3$ when
\[
 \supnorm{\mathbb F_2-\lambda\mathbb F_1-(1-\lambda)\mathbb F_3}>\varepsilon_2+\lambda\varepsilon_1+(1-\lambda)\varepsilon_3 .
\]
Under the hypothesis, and in particular under common contributions, the rejection probability is at most $\alpha$ for all sample sizes. If $\supnorm{F_2-\lambda F_1-(1-\lambda)F_3}>0$, the rejection probability tends to one as $\min_jm_j\to\infty$.
\end{proposition}

\begin{proof}
By the Dvoretzky--Kiefer--Wolfowitz inequality with Massart's constant \citep{dkw, massart}, $\pr(\supnorm{\mathbb F_j-F_j}>\varepsilon_j)\le2\exp(-2m_j\varepsilon_j^2)=\alpha/3$. Under the hypothesis, the statistic is at most $\supnorm{\mathbb F_2-F_2}+\lambda\supnorm{\mathbb F_1-F_1}+(1-\lambda)\supnorm{\mathbb F_3-F_3}$, and a union bound gives level $\alpha$. Under the alternative, the statistic converges almost surely to a positive limit by the Glivenko--Cantelli theorem, while the critical value tends to zero.
\end{proof}

The test concerns a necessary implication. Even exact interpolation must be accompanied by the requirement that the two functions obtained by linear extrapolation to the weights $0$ and $1$, namely $L=F_1-w_1(F_3-F_1)/(w_3-w_1)$ and $U=L+(F_3-F_1)/(w_3-w_1)$, are distribution functions. This requirement can fail. With weights $0.2$, $0.5$ and $0.8$, let $F_1$ and $F_3$ be uniform on $[0,1]$ and $[2,3]$ and let $F_2=(F_1+F_3)/2$; interpolation holds, but the extrapolation gives $L(1)=4/3$, so no common pair of distribution functions exists. Conversely, when both extrapolations are distribution functions, interpolation at every measured weight yields a common-contribution representation. An intermediate design thus buys a specification test at the cost in precision quantified after Corollary~\ref{cor:design}.

\section{Numerical illustration}\label{sec:numerical}

\begin{figure}[t]
\centering\includegraphics[width=\linewidth]{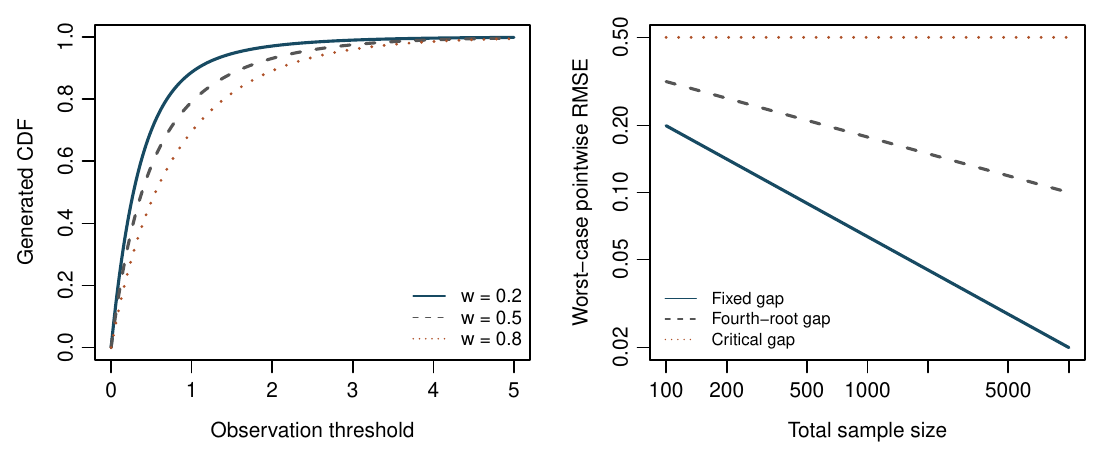}
\caption{Left: generated laws $F_w=wU+(1-w)L$ for $w\in\{0.2,0.5,0.8\}$, with exponential contributions $U$ and $L$ of rates one and three. The middle curve is the arithmetic mean of the outer curves. Right: exact worst-case pointwise root mean squared error $1/(g\sqrt n)$ of $\widehat\Delta$ for balanced two-mass designs with gaps $g=1/2$, $n^{-1/4}$ and $2n^{-1/2}$, that is, $D=n/16$, $n^{1/2}/4$ and $1$.}\label{fig:design}
\end{figure}

Figure~\ref{fig:design} illustrates the affine structure of the design experiment and the three regimes of Theorem~\ref{thm:risk}: fixed gap, $D\asymp n$; fourth-root gap, $D\to\infty$ with $D/n\to0$; critical gap, $D=1$ for every $n$.

For a check of the pointwise scale, take $U=L$ uniform on $[0,1]$ and $x_0=1/2$. Every $F_i(x_0)$ then equals $1/2$, the variance bound in Theorem~\ref{thm:risk} is attained, and $\widehat\Delta(x_0)$ is a scaled difference of two independent binomial counts with success probability $1/2$. Table~\ref{tab:mc} compares Monte Carlo root mean squared errors from 20{,}000 replications with the exact values. At $n=6400$ the fixed gap gives an error near $0.025$, while the critical gap gives an error near $0.5$, although both designs identify $(U,L)$ in the population.

\begin{table}[t]\centering
\caption{Pointwise root mean squared error of $\widehat\Delta(1/2)$ under balanced two-mass designs. Entries are Monte Carlo estimates from 20{,}000 replications, with exact values in parentheses.}\label{tab:mc}
\begin{tabular}{rccc}\toprule
$n$ & $g=1/2$ & $g=n^{-1/4}$ & $g=2n^{-1/2}$\\\midrule
400 & 0.1001 (0.1000) & 0.2246 (0.2236) & 0.4984 (0.5000)\\
1600 & 0.0502 (0.0500) & 0.1587 (0.1581) & 0.5004 (0.5000)\\
6400 & 0.0251 (0.0250) & 0.1120 (0.1118) & 0.4995 (0.5000)\\\bottomrule
\end{tabular}\end{table}

To assess uniform error, we generated data from \eqref{eq:model} with $U$ and $L$ exponential with rates one and three, as in Fig.~\ref{fig:design}, under the same nine designs, with 2000 replications each. The supremum norm was computed exactly. Table~\ref{tab:sup} shows that, across the nine designs, $D^{1/2}$ times the root mean squared uniform error of $\widehat\Delta$ ranged from $0.880$ to $0.909$, so the uniform error is governed by $D$ and not by $n$. In the critical design, the pointwise worst-case variance is the same at $n=400$ and $n=6400$, and the simulated uniform errors are similar. In that design the unbiased contrast has uniform error near $0.88$, worse than the trivial estimator $0$, whose uniform error is $\supnorm{\Delta}=0.385$, as anticipated in the first remark after Theorem~\ref{thm:risk}. The 0.95 quantile of $D^{1/2}\supnorm{\widehat\Delta-\Delta}$ is about $1.34$, compared with the guaranteed radius $r_{0.05}=5.22$ of Proposition~\ref{prop:band}; the band covered $\Delta$ in every replication and is conservative by a factor of about four.

\begin{table}[t]\centering
\caption{Uniform error under balanced two-mass designs with exponential contributions of rates one and three, from 2000 replications per design. RMSE, root mean squared error of the supremum distance; $q_{0.95}$, empirical 0.95 quantile.}\label{tab:sup}
\begin{tabular}{rlrcccc}\toprule
$n$ & $g$ & $D$ & RMSE $\widehat\Delta$ & $D^{1/2}\,$RMSE $\widehat\Delta$ & $D^{1/2}q_{0.95}$ & RMSE $\widehat U$\\\midrule
400 & $1/2$ & 25 & 0.178 & 0.889 & 1.356 & 0.100\\
 & $n^{-1/4}$ & 5 & 0.397 & 0.887 & 1.329 & 0.204\\
 & $2n^{-1/2}$ & 1 & 0.880 & 0.880 & 1.328 & 0.443\\[2pt]
1600 & $1/2$ & 100 & 0.090 & 0.896 & 1.337 & 0.051\\
 & $n^{-1/4}$ & 10 & 0.284 & 0.898 & 1.338 & 0.144\\
 & $2n^{-1/2}$ & 1 & 0.882 & 0.882 & 1.330 & 0.442\\[2pt]
6400 & $1/2$ & 400 & 0.045 & 0.893 & 1.338 & 0.025\\
 & $n^{-1/4}$ & 20 & 0.203 & 0.909 & 1.358 & 0.102\\
 & $2n^{-1/2}$ & 1 & 0.891 & 0.891 & 1.326 & 0.446\\\bottomrule
\end{tabular}\end{table}

For the specification test of \S\ref{sec:check}, we used weights $0.2$, $0.5$ and $0.8$, equal group sizes $m\in\{200,800,3200\}$, $\alpha=0.05$ and 2000 replications. Under common contributions the test never rejected, in any of the three settings. Under an alternative in which the lower contribution of the middle group is exponential with rate two instead of three, so that the interpolation error has supremum $2/27\approx0.074$, the empirical rejection rates were $7/2000$, $254/2000$ and $1990/2000$. The test is conservative but consistent, as Proposition~\ref{prop:check} states.

The ancillary file \texttt{design.R} (base R) regenerates Fig.~\ref{fig:design} and Table~\ref{tab:mc} and verifies the functional interpolation identity on a grid; \texttt{simulation.py} (Python with NumPy) regenerates Table~\ref{tab:sup} and the rejection rates.

\section{Discussion}\label{sec:discussion}

For a fixed generator, the ambiguity comes from the unobserved allocation of probability across the two branches. A change of generator reveals that allocation only if its action on each branch is known. If the numerical values of the weights are themselves uncertain, knowing their order still leaves an affine ambiguity: replacing $w_i$ by $\gamma_0+\gamma_1w_i$, with $\gamma_1>0$ when the order is known, $\Delta$ by $\Delta/\gamma_1$ and $L$ by $L-\gamma_0\Delta/\gamma_1$ leaves every observed law unchanged whenever the transformed weights and contributions remain admissible. An auxiliary measurement of the weights or a substantive constraint is then needed.

There are thus two distinct routes to named endpoints in the examples studied here. A shape restriction can separate their tails within one distribution, as in Proposition~\ref{prop:tails}; this route applies to the normal--Weibull--Weibull wind-speed model, but it provides population identification without a finite-sample guarantee. Alternatively, a controlled change in generator mass separates the distribution functions on the whole observation space, with precision governed by the spread $D$ of the recorded weights rather than by the sample size. This second route requires an actual protocol, or several populations for which the invariance of the conditional branch laws is defensible, and Proposition~\ref{prop:check} offers a check of that invariance.

Several extensions remain open: the exact minimax risk for finite $D$; a sharp risk bound with estimated weights; error bounds for the original quantile endpoints near a generator tail, where $H^{-1}$ is not uniformly continuous; and confidence bands with less conservative calibration than the universal constant in Proposition~\ref{prop:band}.

\appendix
\section*{Appendix: Proofs}
\addcontentsline{toc}{section}{Appendix: Proofs}

\begin{lemma}\label{lem:max}
Let $X_1,\dots,X_n$ be independent with arbitrary distribution functions $F_1,\dots,F_n$, and let $a_1,\dots,a_n$ be deterministic. Then $Z(x)=\sum_ia_i\{Y_i(x)-F_i(x)\}$ satisfies $\E\supnorm{Z}^2\le16\sum_ia_i^2$.
\end{lemma}

\begin{proof}
As $Z$ is right-continuous with left limits, $\supnorm{Z}$ is measurable. Let $(X'_i)$ be an independent copy of $(X_i)$, with indicators $Y'_i$, and let $(\epsilon_i)$ be independent Rademacher signs independent of both. Jensen's inequality, applied conditionally on $(X_i)$, gives $\E\supnorm{Z}^2\le\E\supnorm{\sum_ia_i(Y_i-Y'_i)}^2$. The summands are independent and symmetric, so the right-hand side is unchanged when each is multiplied by $\epsilon_i$, and the inequality $(s+t)^2\le2s^2+2t^2$ bounds it by $4\E\supnorm{\sum_i\epsilon_ia_iY_i}^2$. Condition on $(X_i)$ and order the observations, breaking ties arbitrarily. For every $x$, the set $\{i:X_i\le x\}$ is an initial segment of this order, so $\sum_i\epsilon_ia_iY_i(x)$ is one of the partial sums $S_0=0,S_1,\dots,S_n$ of the independent mean-zero terms $\epsilon_ia_i$ taken in that order. Doob's $L^2$ maximal inequality gives $\E\max_k S_k^2\le4\E S_n^2=4\sum_ia_i^2$.
\end{proof}

\begin{proof}[Proof of Theorem~\ref{thm:risk}]
\emph{Upper bounds.} The estimator $\widehat\Delta(x_0)$ is unbiased with variance $D^{-2}\sum_iz_i^2F_i(x_0)\{1-F_i(x_0)\}\le1/(4D)$, with equality when $U(x_0)=L(x_0)=1/2$. For $D>0$, let $a=4D/(1+4D)$. Since $|\Delta(x_0)|\le1$, the estimator $a\widehat\Delta(x_0)$ has risk
\[
 a^2\var\{\widehat\Delta(x_0)\}+(1-a)^2\Delta(x_0)^2\le\frac{a^2}{4D}+(1-a)^2=\frac{1}{1+4D}.
\]
When $D=0$, the estimator $0$ has risk at most one. Since $1+4D\ge1+D$, this also gives $R_n\le(1+D)^{-1}$. For the supremum norm, Lemma~\ref{lem:max} with $a_i=z_i/D$ gives $\E\supnorm{\widehat\Delta-\Delta}^2\le16/D$, and $\supnorm{0-\Delta}\le1$.

\emph{Lower bound.} Let $Q_-$ and $Q_+$ be distribution functions with continuous densities that are positive on $(-\infty,x_0)$ and on $(x_0,\infty)$ respectively and vanish elsewhere. For $|t|\le h\le1/4$, let
\[
 U_t=\{\tfrac12+(1-\bar w)t\}Q_-+\{\tfrac12-(1-\bar w)t\}Q_+,\qquad
 L_t=(\tfrac12-\bar wt)Q_-+(\tfrac12+\bar wt)Q_+ .
\]
Both are continuous distribution functions, so $(U_t,L_t)\in\mathcal C$, and $\Delta_t(x_0)=t$. Under \eqref{eq:model}, $X_i$ falls to the left of $x_0$ with probability $p_i(t)=\tfrac12+z_it\in[\tfrac14,\tfrac34]$, and given its side it has law $Q_-$ or $Q_+$, free of $t$. The Fisher information in $X_i$ is therefore that of a Bernoulli variable with success probability $p_i(t)$, namely $z_i^2/(\tfrac14-z_i^2t^2)\le z_i^2/(\tfrac14-h^2)$, and the sample has information $I(t)\le D/(\tfrac14-h^2)$. Let $q(s)=\cos^2(\pi s/2)$ on $[-1,1]$, a prior density whose Fisher information for location is $\pi^2$, and put $q_h(t)=h^{-1}q(t/h)$, with information $\pi^2/h^2$. The van Trees inequality \citep{vantrees, gill} gives, for every estimator $T$,
\[
 \sup_{(U,L)\in\mathcal C}\E\{T-\Delta(x_0)\}^2\ \ge\ \int_{-h}^h\E_t(T-t)^2\,q_h(t)\,dt\ \ge\ \Big\{\frac{D}{1/4-h^2}+\frac{\pi^2}{h^2}\Big\}^{-1}.
\]
With $h=1/4$ this is $3/\{16(D+3\pi^2)\}$, which is at least $\{16\pi^2(1+D)\}^{-1}$. For $D\ge256$ take $h=D^{-1/4}$; then $DR_n\ge\{(1/4-D^{-1/2})^{-1}+\pi^2D^{-1/2}\}^{-1}\to1/4$, which together with $DR_n\le D/(1+4D)<1/4$ proves (i). The submodel may depend on the design because the risk is a supremum for each fixed design.

\emph{Supremum norm.} Since $\supnorm{T-\Delta}\ge|T(x_0)-\Delta(x_0)|$, the minimax risk in the supremum norm is at least $R_n$; the upper bound $\min(1,16/D)$ was shown above. This proves (ii).

\emph{Uniform consistency.} Suppose $D\to\infty$. The estimator $\widehat U$ equals $\sum_ia_iY_i$ with $a_i=n^{-1}+(1-\bar w)z_i/D$, and $\sum_ia_iF_i=U$. Because $\sum_iz_i=0$ and $n\ge4D$, $\sum_ia_i^2=n^{-1}+(1-\bar w)^2/D\le5/(4D)$, so Lemma~\ref{lem:max} gives $\E\supnorm{\widehat U-U}^2\le20/D$; the same bound holds for $\widehat L$. Let $\widetilde U(x)=\sup_{y\le x}\min[1,\max\{0,\widehat U(y)\}]$, and define $\widetilde L$ similarly. These are right-continuous distribution functions, because $\widehat U=0$ to the left of the smallest observation and $\widehat U=1$ to the right of the largest, and passing to them does not increase the uniform distance to any distribution function. Hence $\sup_{\mathcal C}\E(\supnorm{\widetilde U-U}+\supnorm{\widetilde L-L})\le2(20/D)^{1/2}\to0$. Conversely, suppose $D\le D^*$ along a subsequence, and let $(\widetilde U_n,\widetilde L_n)$ be any estimators. Let $T$ be $\widetilde U_n(x_0)-\widetilde L_n(x_0)$ clipped to $[-1,1]$. Then $|T-\Delta(x_0)|\le\supnorm{\widetilde U_n-U}+\supnorm{\widetilde L_n-L}$ and $|T-\Delta(x_0)|\le2$, so that
\[
 \frac{3}{16(D^*+3\pi^2)}\le\sup_{\mathcal C}\E\{T-\Delta(x_0)\}^2\le2\sup_{\mathcal C}\E\big(\supnorm{\widetilde U_n-U}+\supnorm{\widetilde L_n-L}\big)
\]
along the subsequence, and the right-hand side cannot tend to zero. This proves (iii).
\end{proof}

\begin{proof}[Proof of Proposition~\ref{prop:band}]
Let $f(x_1,\dots,x_n)=\supnorm{\sum_ia_i\{\ind(x_i\le\cdot)-F_i\}}$. Changing $x_i$ alone changes every value of the sum by at most $|a_i|$, and hence changes $f$ by at most $|a_i|$. By the bounded differences inequality \citep{mcd}, $\pr\{f\ge\E f+s\}\le\exp(-2s^2/\lVert a\rVert_2^2)$ for $s>0$. Lemma~\ref{lem:max} gives $\E f\le(\E f^2)^{1/2}\le4\lVert a\rVert_2$. Taking $s=\lVert a\rVert_2\{\log(1/\alpha)/2\}^{1/2}$ proves the inequality. Under \eqref{eq:model}, $\sum_ia_iF_i$ equals $\Delta$, $U$ and $L$ for the three coefficient vectors given after the proposition.
\end{proof}

\begin{proof}[Proof of Proposition~\ref{prop:width}]
Use the submodel $(U_t,L_t)$ from the proof of Theorem~\ref{thm:risk} with $t_0=0$ and $t_1=cD^{-1/2}$; the condition $D\ge16c^2$ gives $t_1\le1/4$. Write $P_0$ and $P_1$ for the corresponding laws of $(X_1,\dots,X_n)$. Given its side of $x_0$, each $X_i$ has the same law under both, so the Kullback--Leibler divergence between $P_1$ and $P_0$ equals that between the laws of the indicators. For a Bernoulli variable with success probability $1/2+z_it_1$, the divergence from the Bernoulli law with success probability $1/2$ is at most the $\chi^2$ divergence $4z_i^2t_1^2$. By independence, the total divergence is at most $4Dt_1^2=4c^2$, and Pinsker's inequality bounds the total variation distance between $P_1$ and $P_0$ by $\surd2\,c$. Hence $P_0(t_1\in I)\ge1-\alpha-\surd2\,c$, and also $P_0(0\in I)\ge1-\alpha$. On the intersection of these two events, $|I|\ge t_1=cD^{-1/2}$, so $P_0(|I|\ge cD^{-1/2})\ge1-2\alpha-\surd2\,c$, which is positive by the choice of $c$.
\end{proof}

\end{document}